\documentclass[10pt,conference]{IEEEtran}
\IEEEoverridecommandlockouts

\usepackage{flushend}

\usepackage{mathtools}
\usepackage[utf8x]{inputenc}

\usepackage{xcolor}

\newcommand{\red}[1]{{\color{red} #1}}
\usepackage{subfigure}
\usepackage{moreverb}
\usepackage{epsfig}
\usepackage{amsmath,amssymb,bm,amsthm,mathrsfs,dsfont}
\usepackage{fancyhdr}
\usepackage{adjustbox,lipsum}
\usepackage[font={small}]{caption}
\usepackage{color,soul}
\usepackage{graphicx}
\usepackage{amsfonts}
\usepackage{cite}
\usepackage{microtype}
\usepackage[colorlinks,bookmarksopen,bookmarksnumbered,citecolor=blue,urlcolor=red]{hyperref}
\usepackage{diagbox} 

\usepackage{algorithmicx}
\usepackage{algpseudocode}
\usepackage[norelsize, linesnumbered, ruled, vlined, lined, boxed, commentsnumbered]{algorithm2e}

\allowdisplaybreaks
\usepackage[nodisplayskipstretch]{setspace} 
\begin{document}
\title{Dynamic Multimodal Sensing-Aided Beam Prediction via Deep Reinforcement Learning 
}
\author{\IEEEauthorblockN{
 Muhammad Hassam\IEEEauthorrefmark{1},
 Abolfazl Zakeri\IEEEauthorrefmark{1},
 Mengyuan Ma\IEEEauthorrefmark{1},
Ahmed Alkhateeb\IEEEauthorrefmark{2},
 and Nhan~Thanh~Nguyen\IEEEauthorrefmark{1}}
 \\
 \IEEEauthorrefmark{1}\normalsize 
Centre for Wireless Communications, University of Oulu, Finland,\\
 Email: 
\{hassam.muhammad@student., \,abolfazl.zakeri@,\,mengyuan.ma@, \,nhan.nguyen@\}oulu.fi
\\
\IEEEauthorrefmark{2}School of Electrical, Computer, and Energy Engineering, Arizona State University, USA, Email: alkhateeb@asu.edu
}
\maketitle
\begin{abstract}
In highly mobile mmWave communications systems, multimodal sensors like cameras, radars, and global positioning system (GPS) provide valuable contextual information that can be exploited for efficient beam management. However, they also introduce additional energy, communications, and processing overheads to the system. In this paper, we propose an intelligent and dynamic multimodal sensing strategy based on deep reinforcement learning. We formulate the sensing optimization problem as a long-term sequential decision-making task that aims to maximize the averaged signal-to-noise ratio. To solve this problem, we develop a deep Q-network (DQN) framework that jointly determines \emph{when} to sense and \emph{which} sensing modality to employ, instead of continuously collecting costly data. The DQN intelligently selects among cost-efficient position-only sensing, high-fidelity multimodal sensing, or fully deactivating sensing and reusing previously acquired data for beam prediction. 
A Lyapunov virtual queue 
is incorporated into the reward function to enforce the average 
sensing budget without requiring future knowledge. Experiments show that the proposed method maintains high beam‑prediction accuracy while reducing the sensing cost by 50\% compared with continuous full sensing. It also achieves a 6.7\% higher Top‑1 accuracy than the random sensing strategy.

\begin{keywords}Multimodal sensing and communications, deep Q-Network, machine learning, beam prediction.
\end{keywords}
\end{abstract}
\section{Introduction}\label{sec:intro}
Millimeter-wave (mmWave) bands offer large available bandwidth and have the potential to support multi-Gbps data rates, making them a key enabler for next-generation wireless systems. However, propagation at these frequencies is characterized by severe path loss and high sensitivity to blockage, which results in low received signal-to-noise ratio (SNR). Consequently, beam training becomes a critical component for maintaining reliable mmWave connectivity. To assist this process, there has been growing interest in multimodal sensing-aided communications, where environmental data such as camera images, light detection and ranging (LiDAR) scans, and global positioning 
system (GPS) coordinates is used to guide beam selection~\cite{Ahmed_deepsense, R_Heath_mag, multimodality_mmwave_mag}. Such sensing-based approaches can reduce beam training overhead~\cite{RHeath_BT_multiuser, Ahmed_seman_dis} and support proactive beam alignment~\cite{multimodality_connected_vechile}, which is particularly important in high-mobility  systems, where frequent beam failures can disrupt communications~continuity.

Recent works have explored how different sensing modalities can be utilized via deep learning methods to improve beam prediction quality~\cite{Ahmed_vision, multimodality_connected_vechile, latin_amr_RH, transformer_sensing, zakeri_RP_globe25sensing, zakeri_drl_sen, Debbah_25_llm, DL_vtc24, Khaled_25, RHeath_BT_multiuser, Walid_ML25}. 
For instance, Charan \textit{et al.}~\cite{Ahmed_vision} showed that fusing camera images with GPS data through deep learning yields accurate beam predictions in real mmWave vehicular deployments with minimal training overhead. Wang \textit{et al.}~\cite{10879509} proposed a deep deterministic policy gradient scheme that outputs continuous beam angles from visual data, demonstrating the potential of deep reinforcement learning (DRL) for beam management. Patel \textit{et al.}~\cite{RHeath_BT_multiuser} demonstrated that sensor-aided learning can simultaneously serve multiple users with near-optimal beamforming and improved spectral efficiency. Overall, these studies show that jointly exploiting visual and positional sensing data consistently outperforms single-modality approaches in beam prediction tasks. 
\\\indent
Although prior works have demonstrated the benefits of multimodal sensing for beam prediction, they typically assume that fresh multimodal sensory data from all modalities is always available. This requires activating multimodal sensors simultaneously and continuously to capture the sensing data. However, acquiring such data not only consumes energy and processing resources, but also incurs substantial processing and communication overheads to handle the collected information. Notably, the cost and overhead also vary across sensing modalities. For example, 
position-only sensing is lightweight and incurs minimal energy consumption, 
whereas multimodal sensing, such as combining camera, LiDAR, and radar, requires significantly more data acquisition, processing, and communication resources. Therefore, two important design questions arise: when sensing should be activated and which modality should be selected at each time slot. While our prior work~\cite{zakeri_drl_sen} addresses the former question using on-off sensing control and leverages position data only, the latter question remains underexplored.

In this paper, we bridge this gap by extending the binary sensing framework of~\cite{zakeri_drl_sen} to a multimodal setting, in which the DRL agent is optimized for dynamic sensing‑modality selection. Specifically, the agent jointly decides \emph{when} to sense and \emph{which} modality to employ. To enable this, we design two modality‑specific pretrained predictors: one for position‑only sensing and another for combined vision‑and‑position sensing. A deep Q-network (DQN) is then trained over a three‑action space to select among these modalities at each time slot, under a Lyapunov‑enforced sensing‑budget constraint. Experiments on the DeepSense 6G dataset (Scenario~6) demonstrate that the proposed framework achieves 99\% Top‑3 beam‑prediction accuracy while using nearly half the sensing cost of conventionally continuous full sensing scheme.
\section{System Model and Problem Formulation}
\label{system_model}
\subsection{System Model}
We consider a downlink mmWave system where a multi-antenna BS equipped with $N$ antennas serves a single-antenna mobile user equipment (UE). The BS  has a multimodal sensing unit capable of acquiring position data and RGB camera images. At each time slot $t=1,2,\dots$, the BS selects an analog beamforming vector $\mathbf{w}(t) \in \mathcal{W}$ for precoding, where $\mathcal{W} = \{\mathbf{w}_1, \dots, \mathbf{w}_M\}$ is the codebook of $M$ candidate beamforming vectors with $\|\mathbf{w}_m\|_{2}^{2} = 1, \forall\, m$.
\\\indent
Let $\mathbf{h}(t)\in\mathbb{C}^{N\times 1}$ denote the channel vector between the BS and the UE at time slot $t$, and let ${s}(t)\in\mathbb{C}$ be the transmitted data symbol with power $\mathbb{E}\{|{{s}(t)}|^2\}=P$. The signal received at the UE is given by
\begin{equation}
    y(t)= \mathbf{h}^{\textsf{H}}(t) \mathbf{w}(t){s}(t) + n(t),
\end{equation}
where $n(t)\in \mathbb{C}$ is additive white Gaussian noise (AWGN) with distribution $\mathcal{CN}(0,\sigma^2)$, and $\sigma^2$ is the noise variance at the UE. We consider the scenario in which the channel state information (CSI) is unavailable due to the fast time‑varying nature of mmWave channels and the prohibitive overhead of acquiring CSI in highly mobile settings.

\begin{figure}[t!]
  \centering
  \includegraphics[width=8.5cm]{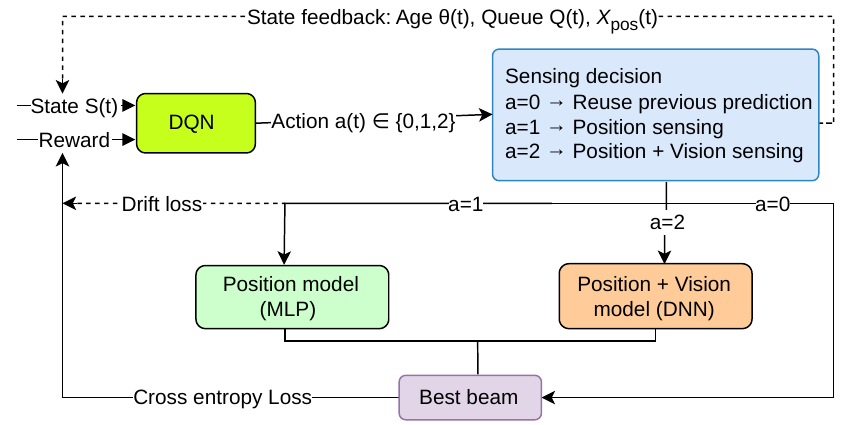}
  \caption{A schematic of the proposed two-module machine learning framework for dynamic multimodal sensing and beam prediction.
  }
  \label{fig_proposed_method}
  \vspace{-3mm}
\end{figure}
\indent
\subsection{Problem Formulation}
The goal of multimodal sensing in this context is to leverage available environmental data to identify the beam that maximizes the received SNR, i.e., $|\mathbf{h}^{\mathsf{H}}(t)\mathbf{w}(t)|^2$. Since the instantaneous channel $\mathbf{h}(t)$ is unavailable, a common approach is to train a deep neural network (DNN) to learn the mapping from sensory observations to optimal beam 
indices using labeled data \cite{Ahmed_vision}. 
In this work, we extend this task to a dynamic joint multimodal sensing and beam prediction problem.


To capture the tradeoff between sensing cost (i.e., data acquisition, pre‑processing, computation, and memory usage) and beam‑prediction accuracy, we introduce a sensing‑modality selection mechanism. Specifically, at each time slot $t$, the BS selects a sensing action $a(t) \in \{0,1,2\}$. The action $a(t)=0$ indicates that no sensing is performed at time $t$ (i.e., idle stage), and the BS instead reuses the beam‑prediction output generated from the most recently acquired sensing data. This previously generated output comes from either the position‑only predictor or the vision‑and‑position predictor, depending on which modality was last used, and incurs no additional sensing cost. The action $a(t)=1$ instructs the BS to acquire fresh position data at a cost of $\xi_1$, while $a(t)=2$ triggers the acquisition of both position and vision data at cost $\xi_2$. We assume that $\xi_1$ and $\xi_2$ satisfy $0 \le \xi_1 < \xi_2$, reflecting that vision‑augmented sensing is more expensive than position‑only sensing.
%
Accordingly, the sensing cost for a given action $a(t)$ 
is given~by 
\begin{equation}\label{eq_sensing_cost}
\xi({a(t)}) = \xi_1\mathds{1}_{\{a(t)=1\}} + \xi_2\mathds{1}_{\{a(t)=2\}},
\end{equation}
where $\mathds{1}_{\{\cdot\}}$ denotes the indicator function, which returns 1 when its argument is true and 0 otherwise.
\\\indent
While sensing more frequently and using costlier modalities tends to improve beam prediction accuracy, it also increases the sensing cost. This creates a fundamental tradeoff between sensing frequency, modality selection, and the resulting communication performance. We optimize this tradeoff as the following problem:
\begin{subequations}
\label{op_1}
\begin{align}
\underset{\{m(t),\, a(t)\}_{t=1,2,\ldots}}{\mbox{maximize}}~~~ &
\limsup_{T\rightarrow \infty } \frac{1}{T} \sum_{t=1}^{T}
\mathbb{E}\!\left[|\mathbf{h}^{\mathsf{H}}(t)\mathbf{w}_{m(t)}|^2\right] \label{eq_obj_fun} \\
\mbox{subject to}~~~~~~~~ &
\limsup_{T\rightarrow \infty } \frac{1}{T} \sum_{t=1}^{T}
\mathbb{E}\!\left[\xi(a(t))\right] \leq \xi^{\mathsf{max}}, \label{eq_cons_sensing}
\end{align}
\end{subequations}
where $m(t)\in\{1,\dots,M\}$ is the selected beam index, ${a(t)\in\{0,1,2\}}$ is the sensing and modality selection action, and $\mathbb{E}\{\cdot\}$ denote the expectation operator taken with respect to the system randomness and potential randomized action sections of $m(t)$ and $a(t)$. 
Additionally, $\xi(a(t))$ is the sensing cost defined in~\eqref{eq_sensing_cost}, and $\xi^{\mathsf{max}}$ denotes the average sensing cost budget. We define the normalized sensing budget as $\alpha \triangleq \frac{\xi^{\mathsf{max}}}{\xi_2}$, where $\xi^{\mathsf{max}} \leq \xi_2$; since the average sensing 
cost cannot exceed the cost of the most expensive modality, which gives $\alpha \in (0,\xi^{\mathsf{max}}]$.
\\
\indent
Problem~\eqref{op_1} is challenging due to unavailability of CSI $\mathbf{h}(t)$. To overcome this challenge, we propose a dynamic and intelligent multimodal sensing framework that  directly learns the mapping from environmental observations to optimal beam selections, as elaborated next. 
 \section{Dynamic Sensing Modality Selection\\ for Beam Prediction}
As illustrated in Fig.~\ref{fig_proposed_method}, the proposed framework comprises three machine learning (ML) modules: a DQN and two pretrained beam predictors. Specifically, these predictors consist of a unimodal position-only model and a multimodal model integrating both position and vision data.
The DQN is trained to learn the optimal sensing strategy, which determines input modality at each time slot. With the availability decision of position and vision data, the two pretrained predictors output the predicted beam. 
The DQN is then trained using the frozen pretrained predictors as its beam prediction back-end.
The key challenge here is that the sensing decisions made by the DQN must remain within the sensing cost budget, which is imposed by constraint~\eqref{eq_cons_sensing}.

To handle constraint~\eqref{eq_cons_sensing}, we rely on the Lyapunov queue stability framework~\cite[Ch.~2]{Neely_Sch}.
A virtual queue $Q(t)$ is introduced to track the cumulative sensing cost relative to the budget, evolving as
\begin{equation}\label{eq_virtualQueue}
    Q(t+1) = \max \Big[ Q(t) + \xi(a(t)) - \xi^{\mathsf{max}},\, 0 \Big],
\end{equation}
where $\xi(a(t))$ is the modality-dependent sensing cost defined in~\eqref{eq_sensing_cost}.
The queue grows whenever the sensing cost exceeds $\xi^{\mathsf{max}}$ and drains otherwise.
By~\cite[Ch.~2]{Neely_Sch}, ensuring constraint~\eqref{eq_cons_sensing} reduces to keeping $Q(t)$ strongly stable, i.e.,
$\limsup_{T\rightarrow \infty} \frac{1}{T}\sum_{t=1}^T \mathbb{E}\{Q(t)\} < \infty.$

The quadratic Lyapunov function $L(Q(t))=\tfrac{1}{2}Q^2(t)$
measures how far the queue deviates from zero. Keeping $Q(t)$
stable requires that this function does not grow indefinitely,
which is achieved by minimizing its expected increase at each
slot~\cite[Ch.~3]{Neely_Sch}.
The resulting one-slot conditional Lyapunov drift $\Delta(t)$ measures the expected increase in $L(Q(t))$ from one slot to the next, given the current state $S(t)$, i.e.,
\begin{equation}\label{eq_drift}
    \Delta(t) \triangleq \mathbb{E}\!\left[ L(Q(t+1)) - L(Q(t)) \,\big|\, S(t) \right].
\end{equation}

Next, we define the cost function for DQN training. 
Following the drift-plus-penalty framework 
of~\cite{Neely_Sch}, the cost at each state-action pair 
$(S(t), a(t))$ is denoted as $\Psi(S(t),a(t))$. The DQN is 
trained to minimize the discounted cumulative cost
\begin{align}
J(\pi)\;=\;\mathbb{E}\!\left[\sum_{t=0}^{\infty}\gamma^t\,
\Psi(S(t),a(t))\right], \qquad 0< \gamma<1,
\end{align}
where $\pi$ represents a decision rule that maps the current 
state $S(t)$ to a ternary sensing action $a(t) \in \{0,1,2\}$. 
The DQN implements $\pi$ by applying $\arg\max$ to its output 
layer, and $\gamma$ is the discount factor. The expectation accounts for randomness
in both action selection and environment transitions under
policy $\pi$.

\textit{DQN State $S(t)$:}
Let $\mathcal{X}(t)$ denote the input to the modality specific 
predictor at slot $t$, and let $\mathcal{X}_{\mathsf{curr}}(t)$ 
be the freshly acquired sensory data at slot $t$. Based on the 
sensing action taken, the predictor receives:
\begin{align}\label{eq_ml_input}
   \mathcal{X}(t) =
   \begin{cases}
     \mathcal{X}_{\mathsf{old}}(t),     & \text{if } a(t)=0 
     \quad \text{(Idle)}, \\
     \mathcal{X}_{\mathsf{pos}}(t),     & \text{if } a(t)=1 
     \quad \text{(Position-only)}, \\
     \mathcal{X}_{\mathsf{img+pos}}(t), & \text{if } a(t)=2 
     \quad \text{(Vision+Position)},
   \end{cases}
\end{align}
where $\mathcal{X}_{\mathsf{old}}(t) = 
\mathcal{X}_{\mathsf{curr}}(t')$ for the most recent $t'$ with 
$a(t') \in \{1,2\}$, $\mathcal{X}_{\mathsf{pos}}(t)$ is the 
current 2D position vector, and 
$\mathcal{X}_{\mathsf{img+pos}}(t)$ is the current RGB image 
concatenated with position data. The DQN state is 
defined as\footnote{Only the position data is included in 
the state as a common representation across all actions, since 
image data is unavailable when $a(t) \in \{0,1\}$. Using image 
features would inflate the state dimension for all actions and 
make DQN training impractical.}
\begin{align}
    S(t) \triangleq \big( \mathcal{X}_{\mathsf{pos}}(t),\, 
    Q(t),\, \theta(t) \big),
\end{align}
where $\theta(t)$ is the age of the most recent sensing event, 
evolving~as
\begin{align}\label{eq_agedynamic}
   \theta(t+1) =
   \begin{cases}
     1,            & \text{if } a(t) \in \{1,2\}, \\
     \theta(t)+1,  & \text{if } a(t)=0.
   \end{cases}
\end{align}

\textit{DQN Training Cost Function:}
The immediate cost $\Psi(S(t),a(t))$ consists of two terms. 
The first is the beam prediction loss from the 
queried modality specific predictor. Because the sensing 
action $a(t)$ determines which predictor is activated, it directly affects the quality of the beam 
prediction. The second term is the Lyapunov drift 
$L(Q(t+1)) - L(Q(t))$, which serves as a penalty term 
whenever the sensing cost exceeds the allowed budget. The beam prediction loss is based on the softmax output 
of the active predictor, ${\Pr\{m^*(t)=i\}=p_i(t)}$, where
\begin{align}
    p_i(t) = \mathsf{softmax}(z_i(t))
    \triangleq \frac{e^{z_i(t)}}{\sum_{j=1}^M e^{z_j(t)}}, 
    \quad i=1,\dots,M,
\end{align}
and $z_i(t)$ is the $i$-th logit of the queried predictor. 
The desired output is a delta function 
$p_i(t) = \delta(i - m^*(t))$, where $m^*(t)$ is the true 
optimal beam index at slot $t$. Accordingly, the beam 
prediction loss is defined using cross-entropy as
\begin{equation}\label{eq_entropyloss}
\mathcal{L}(t) \triangleq -\sum_{i=1}^M \delta(i-m^*(t))\log(p_i(t))
= -\log\bigl(p_{m^*(t)}(t)\bigr).
\end{equation}
The immediate cost function is obtained by combining 
both terms as follows
\begin{align}\label{eq_dqn_cost}
    \Psi(S(t),a(t)) \triangleq V \mathcal{L}(t) + \big( L(Q(t+1)) - 
    L(Q(t)) \big),
\end{align}
where $V \geq 0$ is a tunable parameter that controls the 
tradeoff between beam prediction accuracy and sensing budget 
compliance. A larger value of $V$ places more weight on the 
beam prediction loss, pushing the agent toward more frequent 
sensing using the vision and position modality to improve 
accuracy. Similarly, a smaller value of $V$ reduces the 
influence of the prediction loss relative to the queue 
penalty, encouraging the agent to select idle or 
position only actions to keep the sensing cost within 
the allowed budget.
\\\indent 
Algorithm~\ref{alg:dnn_dqn_training} summarizes the proposed modality selection and beam prediction framework. The DQN is designed to learn an optimal modality selection and sensing policy for selecting among three distinct actions. The framework operates in two sequential stages. In the first stage, both position only, and position plus vision modality-based predictors are trained offline using supervised learning on labeled beam data. In the second stage, the DQN learns the optimal sensing policy by querying these predictors at each time slot to generate beam prediction.
During each slot, an action $a(t) \in \{0, 1, 2\}$ is selected via an $\epsilon$-greedy exploration strategy. This action either commands the system to remain idle or routes the sensing task to one of the two predictors, subsequently triggering updates to the Lyapunov queue and the age of information (AoI) metrics. The resulting cost signal and state transition are stored in a replay memory buffer and utilized to update the Q-network. Upon completion of the training phase, the optimized predictors and the DQN are deployed jointly for real-time beam prediction during~inference.

\begin{algorithm}[t]
\caption{\small Proposed Joint Dynamic Modality Selection and Beam~Prediction Method}
\label{alg:dnn_dqn_training}
\small
\tcc{Initialization}
Set system parameters $V$, $\xi_1$, $\xi_2$, $\xi^{\mathsf{max}}$, 
and initialize the position only predictor, the vision and 
position predictor, and DQN parameters\;
\tcc{Step (1): Train modality-specific predictors}
\For{each predictor (position-only MLP, vision and position 
ResNet18)}{
    \For{each epoch}{
        Sample a mini-batch from the dataset\;
        Compute predictions and cross-entropy loss\;
        Update predictor parameters via backpropagation\;
    }
}

\tcc{Step (2): Train DQN for multimodal sensing decisions}
\For{each episode}{
    Initialize environment and state $S(0)$\;
    \For{each time step $t=1,2,\dots,T$}{
        Choose action $a(t) \in \{0,1,2\}$ using the 
        $\epsilon$-greedy policy\;
        Execute $a(t)$: update $Q(t+1)$ 
        by~\eqref{eq_virtualQueue}, $\mathcal{X}(t)$ 
        by~\eqref{eq_ml_input}, and age $\theta(t+1)$ 
        by~\eqref{eq_agedynamic}, then obtain $S(t+1)$\;
        Query the modality-specific predictor using 
        $\mathcal{X}(t)$ to compute cross-entropy loss 
        in~\eqref{eq_entropyloss}\;
        Compute cost function in~\eqref{eq_dqn_cost}\;
        Store transition $(S(t), a(t), \Psi(t), S(t+1))$ in 
        replay memory\;
        Sample a mini-batch from replay memory and update 
        DQN via Q-learning\;
        Set $S(t) \leftarrow S(t+1)$\;
    }
}

\tcc{Output}
Return the trained modality specific predictors and DQN 
for real time inference (Fig.~\ref{fig_proposed_method})\;
\end{algorithm}

\section{Numerical Results and Discussions} \label{sec_numres}
This section presents the simulation results to evaluate the performance of the proposed method. For comparison, we consider two benchmarks. The first is randomized sensing, where the sensing decision $a(t)$ is chosen randomly with equal probability among the three actions, while the idle action reuses the most recent prediction without update. The second is full sensing, where both the position and  vision modalities are used at every time slot, offering the upper-bound beam prediction accuracy. Performance is evaluated using Top-$k$ accuracy, defined as the probability that the optimal beam lies within the top-$k$ predicted beams.
\\\indent
For the sensing modalities, we use position data and RGB camera images (i.e., vision data) from the DeepSense 6G dataset (Scenario~6)~\cite{Ahmed_deepsense}. The position only expert predictor follows the pretrained model in~\cite{Ahmed_vision}, implemented as a two-layered MLP with each hidden layer containing 1024 neurons and ReLU activations, trained using the Adam optimizer with a learning rate of $0.01$ and a batch size of 32. The position and vision expert predictor is a ResNet18 based fusion network that extracts 512-dimensional image features and concatenates them with the 2D position vector before a final fully connected layer ($514 \rightarrow 33$), trained with the Adam optimizer at a learning rate of $10^{-4}$. The sensing costs are set to $\xi_1=0.8$ for position only sensing and $\xi_2=1.0$ for position and vision sensing. Both modalities require position data acquisition as a shared base. 
Notice that the sensing costs, $\xi_1 = 0.8$ and $\xi_2 = 1.0$, are normalized coefficients representing the relative expense of each modality rather than absolute physical costs.
The normalized sensing budget is set to $\alpha=0.5$ in all~experiments.

\begin{figure}[t]
  \centering
  \includegraphics[width=7cm]{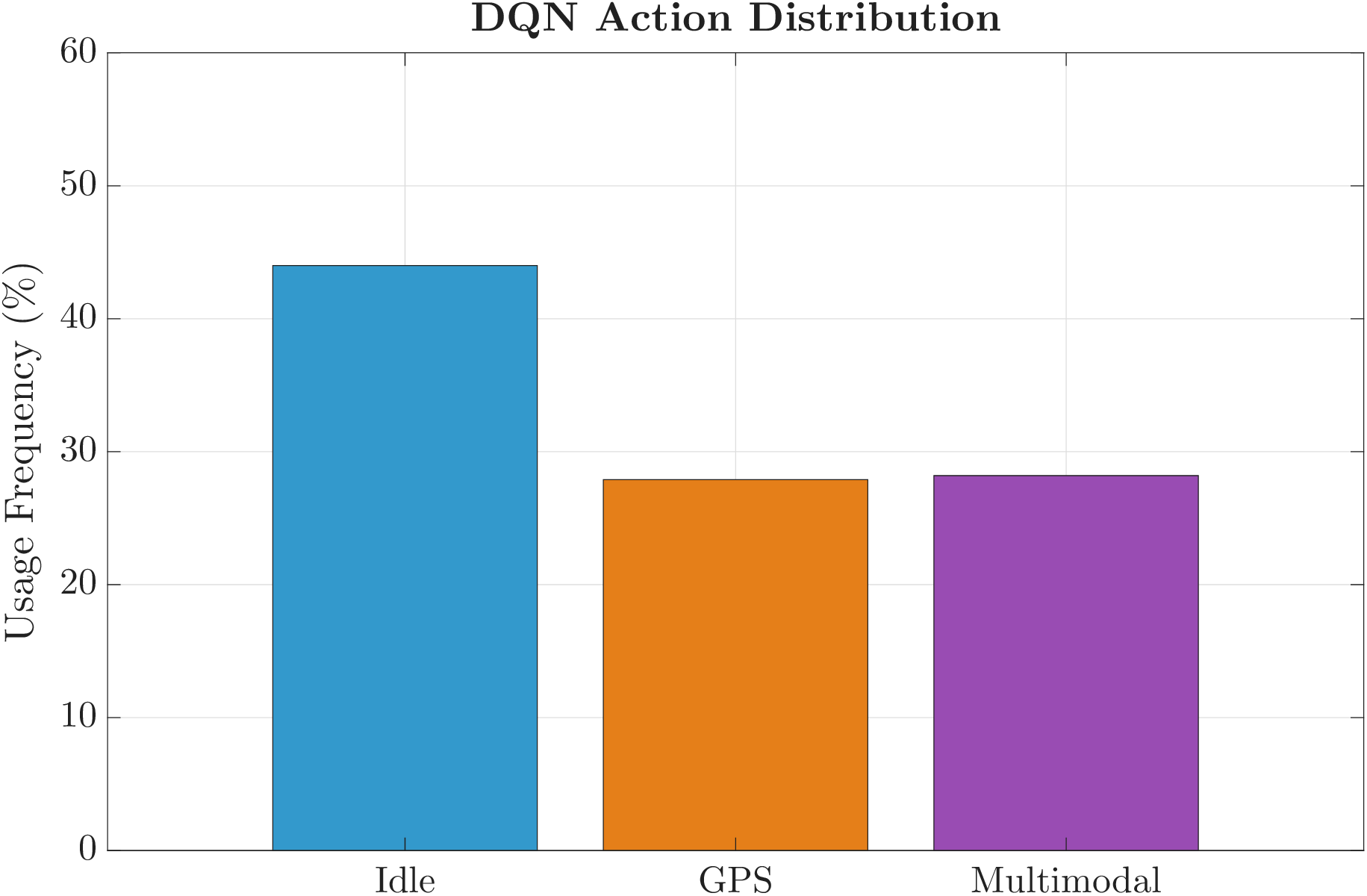}
  \caption{DQN action distribution at $\alpha=0.5$ and $V=60$, showing the proportion of the idle, position-only, and combined position and vision actions. 
  }
  \label{fig_action_dist}
 \vspace{-1em}
\end{figure}

For the DQN module, we employ a three layer fully connected network with 128 neurons in each hidden layer. The DQN state has four dimensions $[\theta(t),\, Q(t),\, x_{\mathsf{pos}}(t),\, y_{\mathsf{pos}}(t)]$, and the output dimension is 3, corresponding to the ternary action space. Training is performed with a discount factor of $0.99999$, a learning rate of $0.001$ using the Adam optimizer, a batch size of 64, and a replay memory of 50{,}000. The model is trained for 300 epochs, each consisting of 400 iterations, with $\epsilon$-greedy exploration decaying from $0.99$ to $0.01$ at a rate of $10^{-5}$ per step. We set $V=60$ and $\alpha=0.5$ as the primary operating point.

Fig.~\ref{fig_action_dist} shows the action distribution of the trained DQN at $\alpha=0.5$ and $V=60$. The agent remains in the idle state 44\% of the time, while position only sensing is used 27.9\% of the time and position and vision sensing is used 28.2\% of the time. The resulting weighted average sensing cost is $0.279 \times \xi_1 + 0.282 \times \xi_2 \approx 0.5005$, which satisfies the target budget $\alpha=0.5$ with high precision. The DQN intelligently distributes sensing across both modalities, and almost half of the time it chooses not to sense at all. This confirms that the Lyapunov queue effectively regulates the sensing frequency without explicitly constraining individual actions. Furthermore, the inclusion of $\theta(t)$ in the state allows the DQN to track the staleness of the data and trigger sensing more frequently as the age increases.

\begin{figure}[t]
  \centering
  \includegraphics[width=8cm]{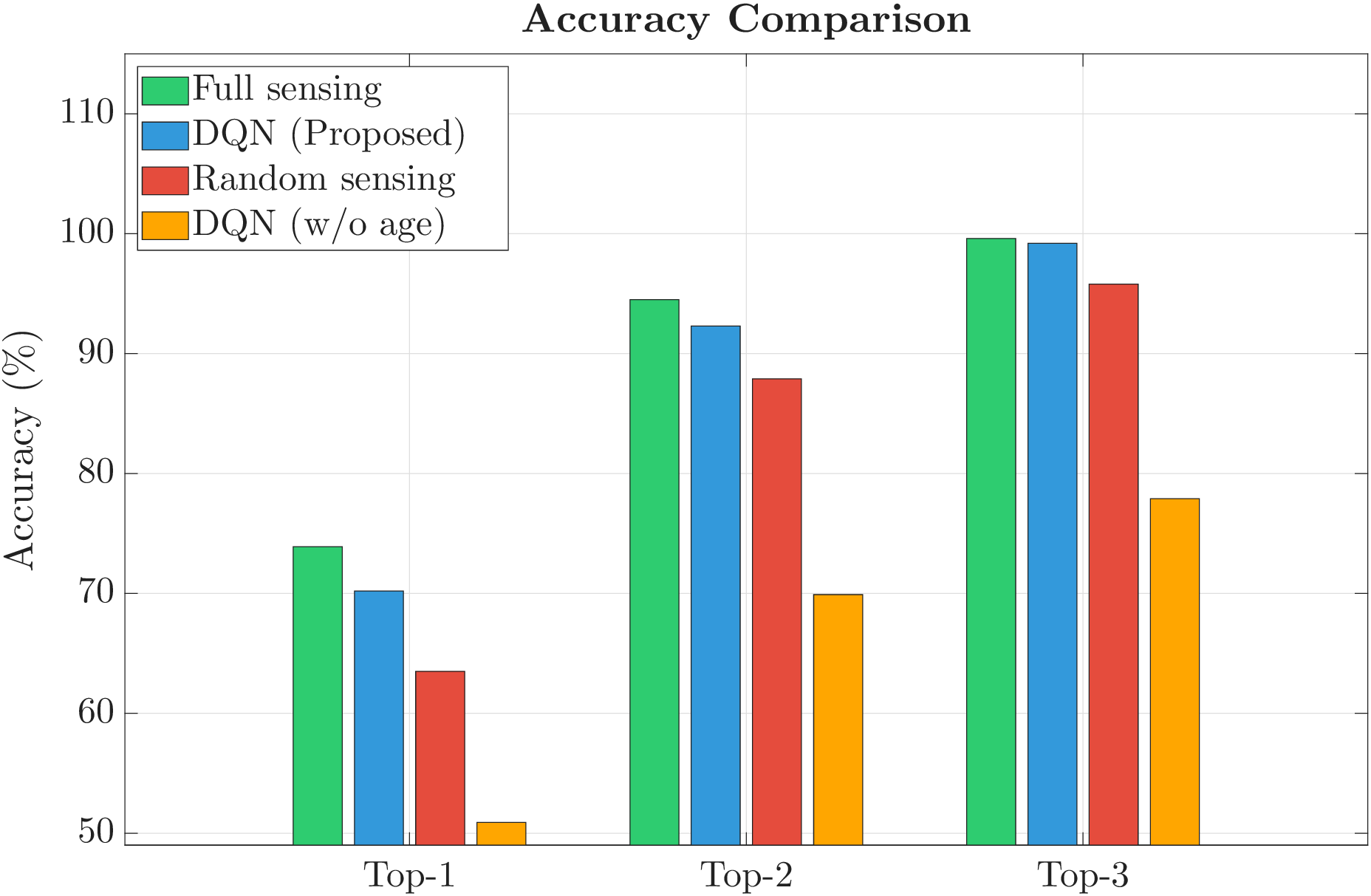}
  \caption{Accuracy comparison between different methods for the normalized sensing budget $\alpha=0.5$ and $V=60$}
  \label{fig_topk_accu_}
 \vspace{-1em}
\end{figure}

Fig.~\ref{fig_topk_accu_} presents the Top-1, Top-2, and 
Top-3 beam prediction accuracies for different methods at 
$\alpha=0.5$ and $V=60$, and Table~\ref{tab_results} further quantifies the accuracy 
gains of the proposed DQN over the considered baselines. It is observed that the proposed DQN method achieves 70.5\% 
Top-1 accuracy while reducing sensing overhead by nearly 
50\% compared to full sensing (73.9\%). Compared to baseline~1 
(i.e., the DQN without AoI), the proposed method 
achieves a gain of 19.3\% in Top-1 accuracy. This demonstrates that excluding the AoI, $\theta(t)$, from the state representation results in significant performance degradation. This confirms that $\theta(t)$ plays a critical role in learning an effective sensing policy. Furthermore, when comparing with baseline~2 (randomized 
sensing), the proposed method achieves accuracy gains of $\{3.4\%, 4.4\%, 6.7\%\}$
in Top-1, 2, and 3 performance, respectively, demonstrating that the DQN learns 
a significantly better sensing strategy than random 
modality selection.

\begin{table}[t]
\centering
\caption{Performance gain of the proposed DQN over baselines at $\alpha=0.5$ and $V=60$. \textit{Baseline 1} is the DQN w/o age, and \textit{baseline~2} is the random modality selection approach.}
\label{tab_results}
\renewcommand{\arraystretch}{1.3}
\resizebox{\columnwidth}{!}{%
\begin{tabular}{lccc} 
\hline
\textbf{Methodology} & \textbf{Top-1 gain} & \textbf{Top-2 gain} & \textbf{Top-3 gain}  \\
\hline\hline
Prop. over \textit{baseline 1} & +19.3\% & +22.4\% & +21.3\%  \\
Prop. over \textit{baseline 2} & +6.7\% & +4.4\% & +3.4\%  \\
\hline
\end{tabular}%
}
\end{table}

\section{Conclusions}\label{se_concl}
We studied a dynamic sensing-aided communication framework that combines Lyapunov optimization with deep 
reinforcement learning for beam prediction under an average 
sensing cost budget. The framework integrates a DNN for beam 
prediction with a DQN for sensing decisions, where the DQN state 
incorporates the virtual queue, the DNN input, and the age of 
the most recent sensing data. A customized cost function was 
designed by combining cross-entropy loss with the Lyapunov drift. 
Evaluations on the DeepSense 6G Scenario~6 dataset showed that 
the proposed method reduces sensing cost by nearly~50\% with 
minimal loss in beam prediction accuracy. The results also show that including the age of sensing data in the DQN state improves beam prediction accuracy. Future work will explore extending the framework to additional sensing modalities and different deployment scenarios to further assess its generalization.

\section{Acknowledgments}
This work was supported by the Research Council of Finland through 6G Flagship Program (grant 369116), FunISAC (grant 359093), DIRECTION (grant number 354901), and DYNAMICS  (grant number 24305016) projects.

\bibliographystyle{ieeetr}
\bibliography{Bio/conf_short,
Bio/IEEEabrv,
Bio/Bibliography, Bio/ML_Bio, Bio/multimodalsensing_Bio, Bio/multimodal_Hessam}

@ARTICLE{transformer_sensing,
  author={Cui, Yuanhao and Nie, Jiali and Cao, Xiaowen and Yu, Tiankuo and Zou, Jiaqi and Mu, Junsheng and Jing, Xiaojun},
  journal=IEEE_J_STSP, 
  title={Sensing-Assisted High Reliable Communication: A Transformer-Based Beamforming Approach}, 
  year={Jul. 2024},
  volume={18},
  number={5},
  pages={782-795},
  doi={10.1109/JSTSP.2024.3405859}}

@INPROCEEDINGS{latin_amr_RH,
  author={Oliveira, Ailton and Suzuki, Daniel and Bastos, Sávio and Correa, Ilan and Klautau, Aldebaro},
  booktitle= latin_amr, 
  title={Machine Learning-Based mmWave {MIMO} Beam Tracking in {V2I} Scenarios: Algorithms and Datasets}, 
  year={Medellin, Colombia, Dec. 2024},
  volume={},
  number={},
  pages={1-5},
  doi={10.1109/LATINCOM62985.2024.10770674}}

@INPROCEEDINGS{Ahmed_vision,
  author={Charan, Gouranga and Osman, Tawfik and Hredzak, Andrew and Thawdar, Ngwe and Alkhateeb, Ahmed},
  booktitle=wcnc, 
  title={Vision-Position Multi-Modal Beam Prediction Using Real Millimeter Wave Datasets}, 
  year={Austin, TX, USA, Apr. 2022},
  volume={},
  number={},
  pages={2727-2731},
  doi={10.1109/WCNC51071.2022.9771835}}

@ARTICLE{multimodality_connected_vechile,
  author={Mollah, Muhammad Baqer and Wang, Honggang and Karim, Mohammad Ataul and Fang, Hua},
  journal= IEEE_J_CCN, 
  title={Multi-Modality Sensing in {mmWave} Beamforming for Connected Vehicles Using Deep Learning}, 
  year={Early Access, 2025},
  volume={},
  number={},
}

@Book{Neely_Sch,
  title={Stochastic network optimization with application to
communication and queueing systems},
  author={M. J. Neely},
  publisher={Synth. Lectures Commun. Netw.},
  year={vol. 3, no. 1, pp. 1–211, Jan. 2010.},
}

@STRING{IEEE_J_STSP       = "{IEEE} J. Sel. Topics Signal Process."}

@STRING{IEEE_J_WCOM       = "{IEEE} Trans. Wireless Commun."}

@STRING{IEEE_J_OpenCOM      =  "{IEEE} Open J. Commun. Soc."}

@STRING{IEEE_J_CCN        = "{IEEE} Trans. on Cogn. Commun. Netw."}

@STRING{IEEE_M_COM        = "{IEEE} Commun. Mag."}

@string{ globecom = {Proc. IEEE Global Commun. Conf.}}

@string{ vtc = {Proc. IEEE Veh. Technol. Conf.}}

@string{ wcnc = {Proc. IEEE Wireless Commun. and Networking Conf.}}

@string{ latin_amr = {Proc. IEEE Latin-American Conf. on Commun. (LATINCOM)}}

@ARTICLE{10879509,
  author={Wang, Heng and Yang, Dihan and Xie, Xin},
  journal={IEEE Internet of Things Journal}, 
  title={A Deep-Reinforcement-Learning-Based Beam Prediction Scheme for Vision-Aided mmWave Wireless Communications}, 
  year={2025},
  volume={12},
  number={11},
  pages={17869-17879},
  doi={10.1109/JIOT.2025.3541104}}

@article{zakeri_drl_sen,
  title={Deep Reinforcement Learning for Dynamic Sensing and Communications},
  author={Zakeri, Abolfazl and Nguyen, Nhan Thanh and Alkhateeb, Ahmed and Juntti, Markku},
  journal={arXiv preprint arXiv:2509.19130},
  year={Sep. 2025}
}

@article{Khaled_25,
  title={Multimodal deep learning-empowered beam prediction in future {THz} {ISAC} systems},
  author={Zhang, Kai and Yu, Wentao and He, Hengtao and Song, Shenghui and Zhang, Jun and Letaief, Khaled B},
  journal={arXiv preprint arXiv:2505.02381},
  year={May 2025}
}

@ARTICLE{R_Heath_mag,
  author={Ali, Anum and Gonzalez-Prelcic, Nuria and Heath, Robert W. and Ghosh, Amitava},
  journal=IEEE_M_COM, 
  title={Leveraging Sensing at the Infrastructure for {mmWave} Communication}, 
  year={Jul. 2020},
  volume={58},
  number={7},
  pages={84-89},
  doi={10.1109/MCOM.001.1900700}}

@ARTICLE{multimodality_mmwave_mag,
  author={Gu, Jerry and Salehi, Batool and Roy, Debashri and Chowdhury, Kaushik R.},
  journal=IEEE_M_COM, 
  title={Multimodality in {mmWave} {MIMO} Beam Selection Using Deep Learning: Datasets and Challenges}, 
  year={2022},
  volume={60},
  number={11},
  pages={36-41},
  doi={10.1109/MCOM.002.2200028}}

@ARTICLE{Ahmed_deepsense,
  author={Alkhateeb, Ahmed and Charan, Gouranga and Osman, Tawfik and Hredzak, Andrew and Morais, Joao and Demirhan, Umut and Srinivas, Nikhil},
  journal=IEEE_M_COM, 
  title={DeepSense {6G}: A Large-Scale Real-World Multi-Modal Sensing and Communication Dataset}, 
  year={Sep. 2023},
  volume={61},
  number={9},
  pages={122-128},
  doi={10.1109/MCOM.006.2200730}}

@ARTICLE{RHeath_BT_multiuser,
  author={Patel, Kartik and Heath, Robert W.},
  journal= IEEE_J_WCOM, 
  title={Harnessing Multimodal Sensing for Multi-User Beamforming in {mmWave} Systems}, 
  year={Dec. 2024},
  volume={23},
  number={12},
  pages={18725-18739},
  doi={10.1109/TWC.2024.3475950}}

@ARTICLE{Ahmed_seman_dis,
  author={Imran, Shoaib and Charan, Gouranga and Alkhateeb, Ahmed},
  journal=IEEE_J_OpenCOM, 
  title={Environment Semantic Communication: Enabling Distributed Sensing Aided Networks}, 
  year={Dec. 2024},
  volume={5},
  number={},
  pages={7767-7786},
  doi={10.1109/OJCOMS.2024.3509453}}

@article{Walid_ML25,
  title={Resource-Efficient Beam Prediction in {mmWave} Communications with Multimodal Realistic Simulation Framework},
  author={Park, Yu Min and Tun, Yan Kyaw and Saad, Walid and Hong, Choong Seon},
  journal={arXiv preprint arXiv:2504.05187},
  year={Apr. 2025}
}

@INPROCEEDINGS{DL_vtc24,
  author={Shi, Binpu and Li, Min and Zhao, Ming-Min and Lei, Ming and Li, Liyan},
  booktitle=vtc, 
  title={Multimodal Deep Learning Empowered Millimeter-{Wave} Beam Prediction}, 
  year={Singapore, Jun. 2024},
  volume={},
  number={},
  pages={1-6},
  doi={10.1109/VTC2024-Spring62846.2024.10683225}}

@article{Debbah_25_llm,
  title={{M2BeamLLM}: Multimodal Sensing-empowered {mmWave} Beam Prediction with Large Language Models},
  author={Zheng, Can and He, Jiguang and Kang, Chung G and Cai, Guofa and Yu, Zitong and Debbah, Merouane},
  journal={arXiv preprint arXiv:2506.14532},
  year={Jun. 2025}
}

@INPROCEEDINGS{zakeri_RP_globe25sensing,
  author={Zakeri, Abolfazl and Nguyen, Nhan Thanh and Alkhateeb, Ahmed and Juntti, Markku},
  booktitle=globecom, 
  title={Constrained Multimodal Sensing-Aided Communications: A Dynamic Beamforming Design}, 
  year={Taipei, Taiwan, Dec. 2025},
  volume={},
  number={},
  pages={4772-4776},
  doi={10.1109/GLOBECOM59602.2025.11431812}}

\end{document}